\documentclass[aps,prx,reprint,showkeys]{revtex4-2}

\usepackage{lipsum}
\usepackage{blindtext}
\usepackage[export]{adjustbox}
\usepackage{graphicx,epsfig,epstopdf}
\usepackage{amsmath,amssymb}
\usepackage{esvect}
\usepackage{color}
\usepackage{subfigure}
\usepackage{array}
\usepackage{tabularx}
\usepackage{multirow}
\usepackage{booktabs}
\usepackage{mathtools}
\usepackage{float}
\usepackage{hyperref}
\usepackage{float}
\newcolumntype{L}[1]{>{\raggedright\arraybackslash}p{#1}}
\newcolumntype{C}[1]{>{\centering\arraybackslash}p{#1}}
\newcolumntype{M}[1]{>{\centering\arraybackslash}m{#1}}
\allowdisplaybreaks

\def\_#1{{\bf #1}}

\def\.{\cdot}

\def\e{\begin{equation}}
\def\f{\end{equation}}
\def\*{^{\displaystyle*}}
\def\=#1{\overline{\overline #1}}

\def\.{\cdot}

\def\##1{{\bf #1\mit}}
\def\_#1{{\bf #1\mit}}
\def\-#1{{\bf #1\mit}}

\usepackage[version=4]{mhchem}

\def\am{\left(\begin{array}{c}}
\def\amm{\left(\begin{array}{cc}}
\def\a{\end{array}\right)}

\def\=#1{\overline{\overline #1}}

\begin{document}

\title{Pure photonic Tellegen effect via magnetic compensation}

\author{Shadi~Safaei Jazi$^{1,*}$} 
\author{Junyoung~Hyun$^{2}$}
\author{Rhodri~Mansell$^{2}$}
\author{Sebastiaan~van~Dijken$^{2}$}
\author{Viktar~Asadchy$^{1}$} 
\email{Corresponding authors: shadi.safaeijazi@aalto.fi,\\  viktar.asadchy@aalto.fi}

\affiliation{
$^1$Department of Electronics and Nanoengineering, Aalto University, P.O.~Box 15500, FI-00076 Aalto, Finland\\
$^2$Department of Applied Physics, Aalto University, P.O.~Box 15100, FI-00076 Aalto, Finland}

\begin{abstract}
\section*{Abstract}

The Tellegen effect, characterized by nonreciprocal magnetoelectric coupling, provides a classical electromagnetic counterpart of axion electrodynamics and enables unique control of light–matter interactions, opening a route towards bias-free optical nonreciprocity. Realizing a pure optical Tellegen response, however, has not been achieved to date, as the magnetization that enables the magnetoelectric coupling also gives rise to undesired gyrotropic responses. Here, we use antiparallel stacking of two perpendicularly magnetized sections in an ultrathin Co/Pt-based multilayer to reduce the net magnetic moment and preserve the magnetoelectric response. We experimentally optimize a 22-nm-thick multilayer and demonstrate a pronounced Tellegen response with strongly suppressed gyroelectric and gyromagnetic contributions. Building on this platform, we numerically design a periodic array of magnetically compensated nanodisks that retains a predominantly pure Tellegen response and then extend the concept to an isotropic metamaterial composed of randomly distributed magnetically compensated nanodisks, which exhibits a substantial Tellegen response. The reduced net moments of these nanodisks are expected to weaken magnetic dipole–dipole interactions and mitigate particle aggregation.

\end{abstract}

\keywords{}

\maketitle

\section{Introduction}

Bianisotropic electromagnetic media exhibit magnetoelectric coupling, whereby electric and magnetic fields contribute to both electric polarization and magnetization. This coupling underlies a broad range of electromagnetic phenomena, including reciprocal chiral effects and nonreciprocal magnetoelectric responses. Among the latter, the diagonal Tellegen effect requires simultaneous breaking of parity symmetry and reciprocity~\cite{Tellegen1948,serdyukov_electromagnetics_2001,asadchy_bianisotropic_2018} and enables a rich variety of light-matter interactions. It is of particular interest because an isotropic Tellegen medium provides an electromagnetic analogue of axion electrodynamics, establishing a connection to phenomena such as the Witten effect, axionic polaritons, and other manifestations of axion physics in condensed-matter and photonic systems~\cite{sikivie_experimental_1983,wilczek_two_1987,NatPhys.Li2010,PhysRevLett.Tercas2018,PhysRevB.Barredo-Alamilla2024,BarredoAlamilla2026Intrinsic}. At the same time, its intrinsic nonreciprocity offers opportunities for unconventional control of electromagnetic waves, including nonreciprocal reflection and transmission, topological photonic states, and spin-dependent thermal radiation~\cite{lindell_electromagnetic_1994,prudencio_optical_2016,he_photonic_2016,khandekar_new_2020}. Despite this broad fundamental and applied interest, the realization of an isotropic Tellegen response in an experimentally practical platform has remained challenging.

Natural magnetoelectric materials can exhibit diagonal Tellegen coupling, yet the associated response is strongly reduced with increasing frequency and becomes particularly weak in the optical regime, where the intrinsically weak magnetic response of conventional materials constrains the strength of electric–magnetic interactions. Engineered electromagnetic media, by contrast, offer substantially greater freedom to tailor the underlying electric and magnetic responses and their mutual coupling, providing a versatile platform for enhancing magnetoelectric effects. This flexibility has driven the development of artificial Tellegen media, from early engineered meta-atoms to planar metasurfaces, with most implementations concentrated at microwave frequencies~\cite{kamenetskii_experimental_2000,tretyakov_artificial_2003,mirmoosa_polarizabilities_2014,kamenetskii_technology_1996,PhysRevB.Radi2016}. Microwave realizations have predominantly employed externally biased magnetic constituents to break reciprocity ~\cite{PhysRevB.Radi2016,NatCommun.Yang2025}. Notably, a recent metamaterial demonstrated a pure and isotropic in-plane Tellegen response by combining gyromagnetic media with resonant metallic structures and oppositely biased magnetic subunits, whose arrangement enables the cancellation of competing gyromagnetic and reciprocal bianisotropic responses~\cite{NatCommun.Yang2025}. That work established the feasibility of selectively isolating the Tellegen response from other possible effect. However, its reliance on externally biased magnetic elements and resonant gyromagnetic response poses severe challenges for extending similar design to optical frequencies.

Extending Tellegen coupling to the optical regime has motivated a range of theoretical approaches, including temporal modulation~\cite{PhysRevApplied.19.024031}, multilayer architectures with alternating magnetization~\cite{PhysRevB.108.115101,Nutskii2025}, and spontaneously magnetized magnetic–dielectric nanostructures~\cite{Nat.Commun.Safaei2024}. The first experimental realization of an optical Tellegen metasurface was subsequently achieved using spontaneously magnetized magnetic–dielectric nanoscatterers, demonstrating a resonant diagonal magnetoelectric response without an external magnetization~\cite{SafaeiJazi2026}. However, substantial gyroelectric and gyromagnetic contributions accompanied the Tellegen response, complicating the use of this platform as an analogue of axion electrodynamics and in nonreciprocal applications that require pure Tellegen coupling.
Theoretical studies have also shown that tailored magnetization textures can suppress competing gyrotropic effects while preserving Tellegen coupling, as demonstrated for idealized radially magnetized cylindrical meta-atoms~\cite{Saltykova2025}.

Here, we experimentally realize a pure optical Tellegen response through magnetic compensation by antiparallel stacking. The film shares the two-section geometry of perpendicular synthetic antiferromagnets (SAFs), which have been explored for magnetic storage~\cite{Wang2023SpinTexturesSAF,Saito2025Strong}, spintronics~\cite{Zheng2025,Duine2018}, and biomedical technologies~\cite{Vemulkar2015,Varvaro2019}. Its two ferromagnetic sections exhibit perpendicular magnetic anisotropy (PMA) and are separated by a nonmagnetic spacer. Their distinct switching fields allow us to prepare the antiparallel state along a minor hysteresis loop. This configuration reduces the net magnetic moment and strongly suppresses competing gyrotropic effects while preserving the Tellegen coupling. Building on this platform, we demonstrate via full-wave simulations that periodic metasurfaces of magnetically compensated nanodisks retain the pure Tellegen response. The reduced net magnetic moment in such nanodisks is also expected to weaken magnetic dipole–dipole interactions and mitigate magnetically driven agglomeration, opening a route towards the experimental realization of isotropic three-dimensional Tellegen colloids.

\section{Results}

\subsection{Distinctive signatures of Tellegen and gyrotropic effects}

Distinguishing the optical Tellegen response from other nonreciprocal effects is essential because magnetization can give rise to both gyroelectric and gyromagnetic couplings, which may coexist with Tellegen coupling in the same structure. Although these responses are all associated with nonreciprocity, they produce distinct signatures in cross-polarized reflection and transmission. Understanding these differences provides a basis for identifying and isolating the Tellegen contribution.

First, we analyze a generic magneto-optical structure with uniaxial (transversely isotropic) symmetry. Such a structure can exhibit several distinct electromagnetic responses, including gyroelectric, gyromagnetic, and Tellegen effects. For light normally incident along the symmetry axis, the induced electric, \(\mathbf{p}\), and magnetic, \(\mathbf{m}\), dipole moments can be expressed in terms of the incident electric, \(\mathbf{E}\), and magnetic, \(\mathbf{H}\), fields as~\cite{SafaeiJazi2026,Nat.Commun.Safaei2024}:
\begin{equation}
\begin{aligned}
\mathbf{p}={}&
\left[\alpha_{\mathrm{e}}\overline{\overline{I}}
+\alpha_{\mathrm{ge}}\overline{\overline{J}}\right]\cdot\mathbf{E}
+
\left[\alpha_{\mathrm{te}}\overline{\overline{I}}
+\alpha_{\mathrm{om}}\overline{\overline{J}}\right]\cdot\mathbf{H},
\\[5pt]
\mathbf{m}={}&
\left[\alpha_{\mathrm{m}}\overline{\overline{I}}
+\alpha_{\mathrm{gm}}\overline{\overline{J}}\right]\cdot\mathbf{H}
+
\left[\alpha_{\mathrm{te}}\overline{\overline{I}}
+\alpha_{\mathrm{om}}\overline{\overline{J}}\right]\cdot\mathbf{E}.
\end{aligned}
\label{eq:dipoles}
\end{equation}
Here, \(\overline{\overline{I}}\) denotes the two-dimensional identity matrix, while \(\overline{\overline{J}}\) is the antisymmetric matrix with nonzero components \(J_{yx}=-J_{xy}=1\), which describes a \(90^\circ\) rotation of an in-plane vector. The collective polarizabilities \(\alpha_{\mathrm{e}}\) and \(\alpha_{\mathrm{m}}\) describe the ordinary reciprocal electric and magnetic responses, respectively. The terms \(\alpha_{\mathrm{ge}}\) and \(\alpha_{\mathrm{gm}}\) represent the nonreciprocal gyroelectric and gyromagnetic responses, while \(\alpha_{\mathrm{te}}\) and \(\alpha_{\mathrm{om}}\) describe the nonreciprocal Tellegen and reciprocal omega couplings, respectively~\cite{SafaeiJazi2026,Nat.Commun.Safaei2024}.
In this work, a ``pure Tellegen response'' means that Tellegen coupling
dominates the gyroelectric and gyromagnetic contributions, even when the
ordinary reciprocal electric and magnetic responses can be larger than the
Tellegen contribution~\cite{NatCommun.Yang2025}. This definition of purity should be distinguished from the one previously considered for the reciprocal structures~\cite{Albooyeh2016Purely}, where
purity referred to the dominance of the magnetoelectric polarizabilities
over the direct electric and magnetic polarizabilities.  

The gyroelectric and gyromagnetic terms are proportional to \(\overline{\overline{J}}\), so they couple the incident fields to dipole components \textit{of the same time-reversal symmetry} oriented \textit{perpendicularly} to those fields. These transverse dipole responses generate cross-polarized scattering in reflection and/or transmission, giving rise to magneto-optical Kerr and/or Faraday effects, respectively. Although the gyroelectric and gyromagnetic contributions enter the electric and magnetic dipole responses differently, both must be considered when characterizing the overall gyrotropic response. Their relative amplitudes and phases determine the resulting cross-polarized scattering.

By contrast, the Tellegen polarizability \(\alpha_{\mathrm{te}}\) describes a diagonal magnetoelectric coupling: the incident magnetic field induces an electric dipole, while the incident electric field induces a magnetic dipole. Thus, the dipoles and the fields which generate them have \textit{opposite time-reversal symmetries} and \textit{parallel} mutual orientations.
The cross-polarized fields radiated by these dipoles interfere constructively in reflection and destructively in transmission.  Consequently, the uniaxial Tellegen effect produces cross-polarized reflection (Kerr effect) and cannot generate cross-polarized transmission (no Faraday effect). Moreover, the strength of the Kerr effect is the same for illuminations from the opposite sides.

\begin{figure}[t]
    \centering
    \includegraphics[width=\columnwidth]{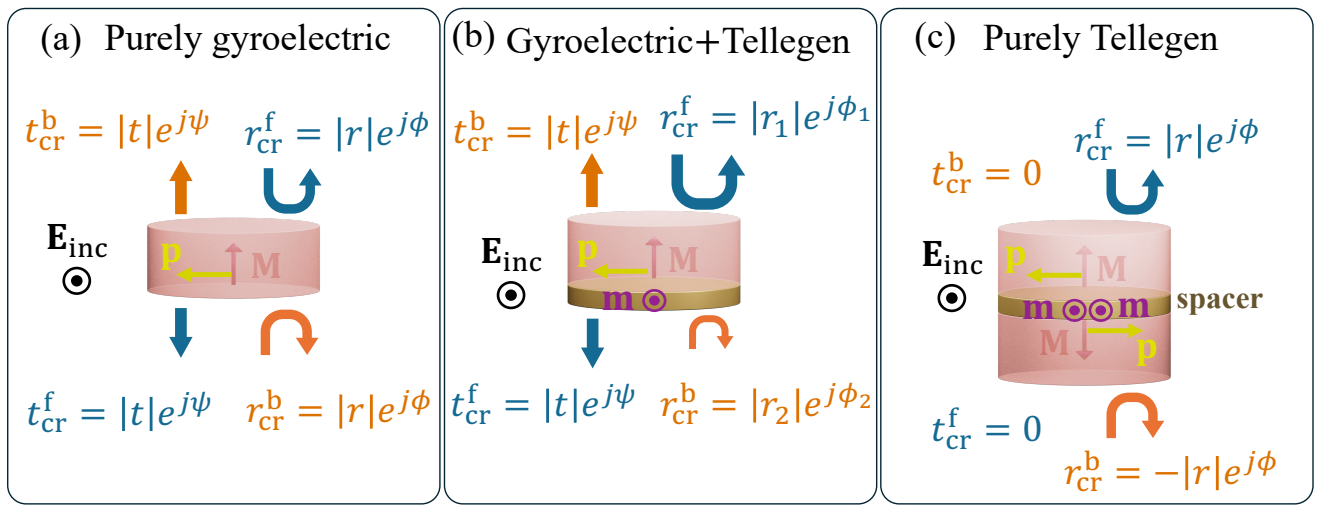}
  \caption{\textbf{Cross-polarized scattering signatures of gyrotropic and Tellegen responses.} The coefficients $r_{\mathrm{cr}}$ and $t_{\mathrm{cr}}$ describe reflection and transmission at normal incidence from planar arrays of nanocylinders in a homogeneous medium. Forward ($\mathrm{f}$, blue) and backward ($\mathrm{b}$, orange) illumination use the same laboratory basis.
\textbf{(a)} Axially magnetized nanocylinder with a purely gyroelectric response. Each coefficient is the same for both directions.
\textbf{(b)} Magneto-optical--dielectric nanodisk with gyrotropic and Tellegen responses. Transmission is symmetric and reflection is generally asymmetric.
\textbf{(c)} Ideally compensated nanodisk with prescribed antiparallel layer magnetizations possessing a purely Tellegen response, $t_{\mathrm{cr}}^{\mathrm{f}}=t_{\mathrm{cr}}^{\mathrm{b}}=0$ and $r_{\mathrm{cr}}^{\mathrm{f}}=-r_{\mathrm{cr}}^{\mathrm{b}}$.}
    \label{Fig1}
\end{figure}

These contrasting signatures are illustrated in Fig.~\ref{Fig1} when comparing three different meta-atom configurations with uniaxial symmetry as a unit cell of a metasurface. 
The schematic considers forward (blue arrows) and backward (orange arrows) illuminations of the meta-atoms with the same incident polarization given by \(\mathbf{E}_{\mathrm{i}}\).  The subscripts \(f\) and \(b\) denote forward and backward illumination, while '\(\mathrm{cr}\)' denotes cross-polarization. For clarity, only the dipole moments relevant to the effects under consideration are depicted.

The first meta-atom example consists of a simple magneto-optical nanocylinder with static vertical magnetization $\textbf{M}$, as shown in Fig.~\ref{Fig1}(a).  At optical frequencies, the magnetization enters the response through the off-diagonal permittivity, giving rise to a purely gyroelectric response with vanishing gyromagnetic and Tellegen polarizabilities of the meta-atom. The incident electric field $\textbf{E}_{\rm inc}$ induces a transverse electric dipole $\textbf{p}$, so a planar array of identically oriented nanocylinders in a homogeneous medium produces cross-polarized reflection and transmission at normal incidence. The mirror symmetry about the array plane makes the cross-polarized reflection and transmission coefficients identical in magnitude and phase for forward and backward illuminations in the fixed laboratory basis, $r_{\mathrm{cr}}^{\mathrm{f}}=r_{\mathrm{cr}}^{\mathrm{b}}$ and $t_{\mathrm{cr}}^{\mathrm{f}}=t_{\mathrm{cr}}^{\mathrm{b}}$.

Figure~\ref{Fig1}(b) shows a bilayer nanodisk with an axially magnetized magneto-optical upper section and a nonmagnetic dielectric lower section. The two dissimilar sections break mirror symmetry about the disk midplane, allowing Tellegen coupling in addition to the gyroelectric and effective gyromagnetic responses~\cite{SafaeiJazi2026,Nat.Commun.Safaei2024}. Tuning the permittivity and thickness of the dielectric section can enhance the Tellegen and gyrotropic responses through a magnetic-dipole Mie resonance~\cite{Nat.Commun.Safaei2024}. Through gyroelectric coupling, the incident electric field drives a transverse electric dipole $\textbf{p}$ in the magneto-optical section. The magnetic near field of this dipole excites a magnetic dipole $\textbf{m}$ in the dielectric section parallel to the incident electric field, providing the electric-to-magnetic part of the Tellegen coupling. For a planar array of these nanodisks embedded in a homogeneous medium, the gyroelectric and gyromagnetic contributions to each scattering coefficient are identical for forward and backward illumination at normal incidence in the fixed laboratory basis. The fields radiated by the Tellegen-induced electric and magnetic dipoles cancel in transmission, leaving a purely gyrotropic cross-polarized signal with $t_{\mathrm{cr}}^{\mathrm{f}}=t_{\mathrm{cr}}^{\mathrm{b}}$. In reflection, these fields add, and the resulting Tellegen contribution reverses sign when the illumination direction is reversed (in the fixed laboratory basis). Its interference with the direction-independent gyrotropic contribution therefore gives different complex reflection coefficients in general, $r_{\mathrm{cr}}^{\mathrm{f}}\ne r_{\mathrm{cr}}^{\mathrm{b}}$.

Inspired by the magnetically compensated planar multilayers proposed to realize an effective axion response~\cite{PhysRevB.108.115101}, we introduce the magnetically compensated nanodisk shown in Fig.~\ref{Fig1}(c). The nanodisk comprises two identical magneto-optical sections with prescribed, equal, and opposite axial magnetizations, separated by a nonmagnetic dielectric spacer. In the ideal symmetric geometry, combined spatial inversion and time reversal forbid the effective gyroelectric and gyromagnetic responses while allowing diagonal pure Tellegen coupling. The incident electric field drives oppositely oriented transverse electric dipoles $\textbf{p}$ in the two magnetic sections. Because the dipoles lie on opposite sides of the spacer, their magnetic near fields reinforce each other inside the spacer, exciting a net magnetic dipole $\textbf{m}$ parallel to the incident electric field. For a planar array of these nanodisks in a homogeneous medium at normal incidence, the fields radiated by the Tellegen-induced electric and magnetic dipoles cancel in transmission and add in reflection. Due to the absence of the effective gyrotropic response, the resulting cross-polarized transmission vanishes, $t_{\mathrm{cr}}^{\mathrm{f}}=t_{\mathrm{cr}}^{\mathrm{b}}=0$, and the cross-polarized reflection has equal magnitude and opposite sign for forward and backward illumination in the fixed laboratory basis, $r_{\mathrm{cr}}^{\mathrm{f}}=-r_{\mathrm{cr}}^{\mathrm{b}}$. At the local material level, nonreciprocity arises solely from the gyroelectric permittivity of the magnetic sections. The Tellegen coupling emerges from the layered geometry and is the sole effective nonreciprocal response of the meta-atom in the limit of complete gyrotropic compensation.


\subsection{Magnetic compensation in ultrathin Co/Pt multilayers}

We implement the magnetic compensation scheme similar to the one in Fig.~\ref{Fig1}(c) in a continuous ultrathin Co/Pt-based multilayer. The film retains its antiparallel magnetization state after the applied field is removed. The structure exploits perpendicular magnetic anisotropy (PMA) in Co/Pt multilayers. At the Co/Pt interfaces, mixing of Co and Pt electronic orbitals, together with strong spin–orbit coupling, makes magnetization perpendicular to the film energetically favourable in the ultrathin Co layers~\cite{Carcia1988,Bruno1989,Nakajima1998}. The multilayer combines two such magnetic sections separated by a nonmagnetic spacer.

\begin{figure}[t]
    \centering
    \includegraphics[width=0.8\columnwidth]{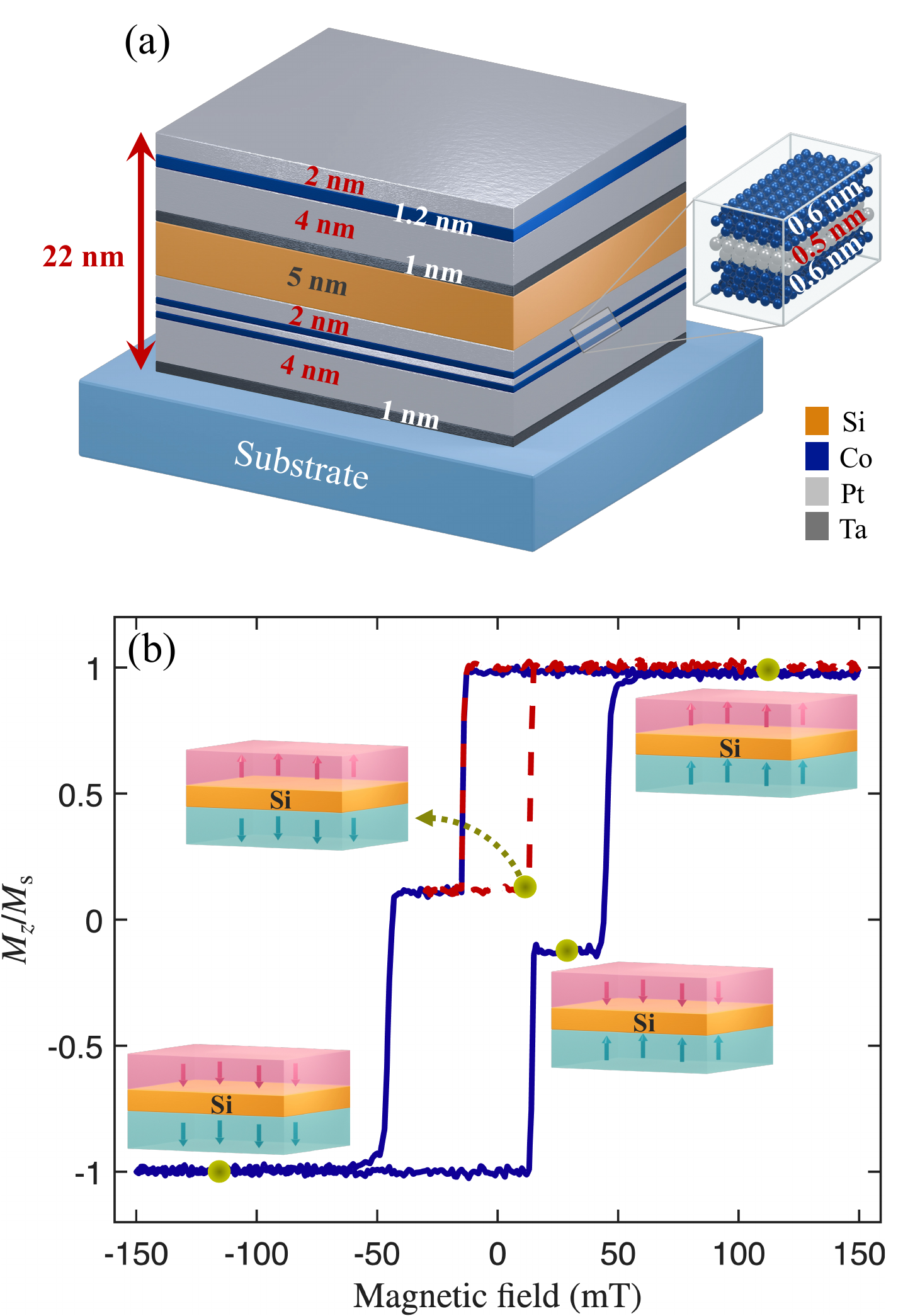}
    \caption{\textbf{Magnetic characterization of the ultrathin Co/Pt-based multilayer.}
    \textbf{(a)} Schematic illustration of the optimized multilayer, comprising two magnetic sections separated by a Si spacer.
    \textbf{(b)} VSM hysteresis loops showing the magnetic reversal of the two magnetic sections. $M_z$ refers to the combined $z$-oriented magnetization in the multilayer film, i.e., net magnetization in the film.
    The solid blue and dashed red lines correspond to the major and minor hysteresis loops, respectively. The four insets illustrate the magnetization states in the multilayer film corresponding to the four horizontal segments of the hysteresis curve.}
    \label{Fig2}
\end{figure}

The experimentally optimized multilayer structure is shown schematically in Fig.~\ref{Fig2}(a), with the layer sequence
\(\mathrm{Ta}(1)/\allowbreak\mathrm{Pt}(4)/\allowbreak\mathrm{Co}(0.6)/\allowbreak
\mathrm{Pt}(0.5)/\allowbreak\mathrm{Co}(0.6)/\allowbreak\mathrm{Pt}(2)/\allowbreak
\mathrm{Si}(5)/\allowbreak\mathrm{Ta}(1)/\allowbreak\mathrm{Pt}(4)/\allowbreak
\mathrm{Co}(1.2)/\allowbreak\mathrm{Pt}(2)\),
where the thicknesses are given in nm. The resulting stack is approximately \(22\)-nm thick and consists of two Co/Pt-based magnetic sections separated by a \(5\)-nm Si spacer. The multilayer film was fabricated using magnetron sputtering (see details in Methods).
The magnetic sections were designed to provide comparable magnetic moments while maintaining PMA, such that their magnetizations can form an antiparallel configuration with a small net magnetic moment. 
The \(5\)-nm amorphous Si spacer separates the two magnetic sections and is designed to suppress direct interlayer exchange. For prescribed antiparallel magnetizations, the spacer thickness can affect the strength of the optical Tellegen response. It is worth mentioning that the Tellegen response for prescribed antiparallel magnetizations remains nonzero even in the zero-spacer limit (see Supplementary Section~1).
The Ta/Pt underlayers support film growth. 
Although our analysis here focuses on the configuration described above, alternative material choices, layer thicknesses, and stacking sequences can also suppress gyrotropic contributions while retaining the Tellegen response. Several alternative multilayer configurations that we fabricated and characterized can be found in Supplementary Section~2.

The magnetic reversal of the optimized ultrathin film was characterized by vibrating-sample magnetometry (VSM), as shown in Fig.~\ref{Fig2}(b). 
The high loop squareness, with near-saturation remanence and sharp switching transitions, is consistent with a well-defined perpendicular magnetic easy axis and abrupt magnetization reversal. 
The major hysteresis loop (blue solid line) exhibits two distinct reversal events, reflecting the sequential switching of the two magnetic sections. Between successive switching events, the major loop exhibits plateaus
at \(M_z/M_{\rm s}\approx +0.11\) on the descending branch and
\(M_z/M_{\rm s}\approx -0.13\) on the ascending branch, consistent
with antiparallel alignment of the two magnetic sections
(\(M_{\rm s}\) is the saturation magnetization of the entire film). Starting from saturation, the first reversal on the major loop occurs after the applied field changes sign. We prepare the remanent antiparallel state by reversing one section and returning to zero field along the minor loop (red dashed line). The low net magnetization at \(H=0\) shows that the prepared state is retained at remanence. The nearly centered minor loop is consistent with a small net magnetic bias on the reversing section.


\subsection{Experimental characterization of the optical Tellegen response}
\begin{figure*}[t]
    \centering
    \includegraphics[width=\textwidth]{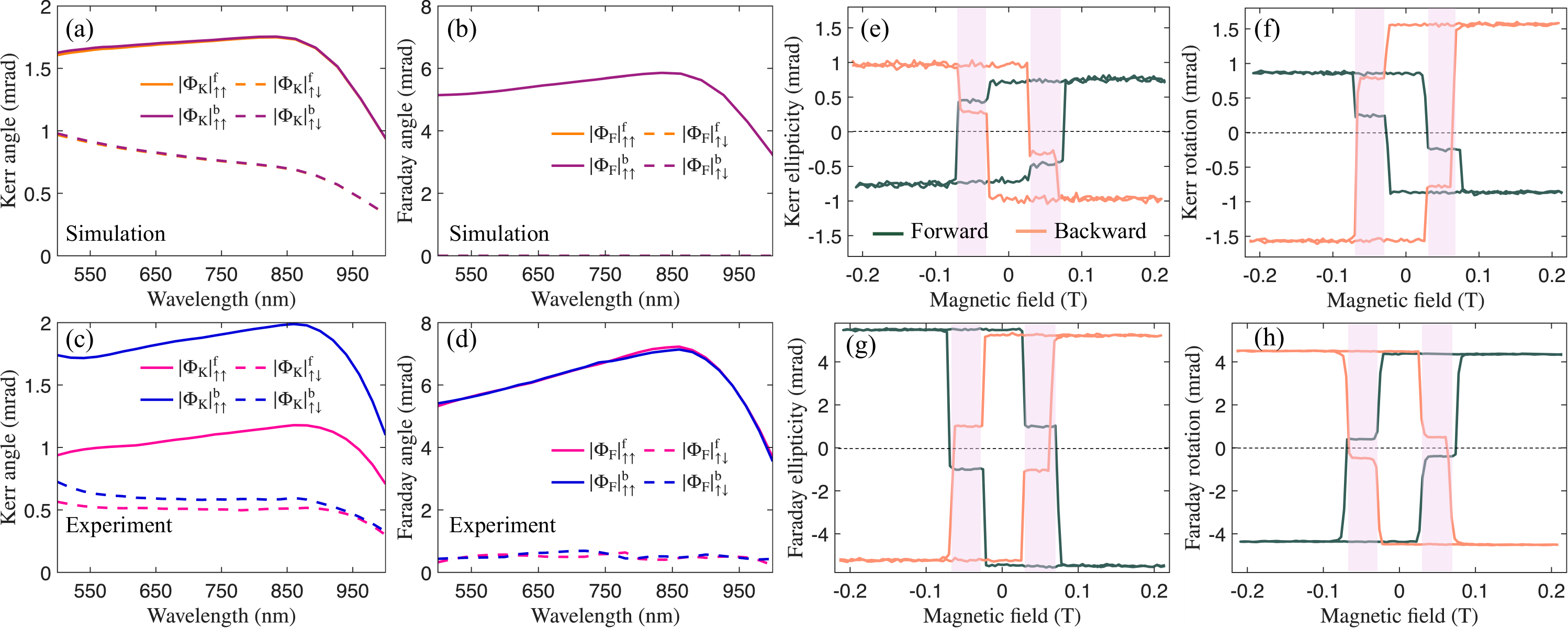}
   \caption{\textbf{Simulated and measured magneto-optical responses of
the Co/Pt-based multilayer.}
\textbf{(a,b)} Simulated Kerr (\(|\Phi_{\mathrm K}|\)) and Faraday
(\(|\Phi_{\mathrm F}|\)) angle magnitudes, respectively, for the ideal
symmetric multilayer.
\textbf{(c,d)} Corresponding measurements for the fabricated multilayer.
In (a--d), solid and dashed curves denote parallel and antiparallel
magnetization configurations, respectively, and superscripts
\(\mathrm f\) and \(\mathrm b\) denote forward and backward illumination.
\textbf{(e,f)} Measured polar Kerr ellipticity and rotation hysteresis curves, respectively,
as functions of the applied magnetic field.
\textbf{(g,h)} Corresponding Faraday ellipticity and rotation hysteresis curves.
In (e--h), dark green and orange curves denote forward and backward
illumination, respectively, and the wavelength of 800~nm was chosen. Pink shaded regions mark the antiparallel plateaus
on the corresponding field-sweep branches.}
    \label{Fig3}
\end{figure*}

In an ideal symmetric multilayer, the parallel magnetic state ($\uparrow\uparrow$) preserves spatial inversion symmetry, which forbids Tellegen coupling. At normal incidence, gyrotropy therefore produces finite Kerr and Faraday responses, each with the same magnitude for forward and backward illumination, as illustrated by the gyroelectric case in Fig.~\ref{Fig1}(a). In the antiparallel state ($\uparrow\downarrow$), the gyrotropic contributions of the two magnetic sections cancel. The remaining Tellegen coupling gives a vanishing Faraday response and a finite Kerr response of equal magnitude for illumination from either side (Fig.~\ref{Fig1}(c)). To test these predictions, we simulate a symmetric multilayer comprising two identical Co/Pt-based magnetic sections, each \(9.5~\mathrm{nm}\) thick, separated by a \(5~\mathrm{nm}\) Si spacer (see Methods). The forward and backward spectra nearly overlap in Figs.~\ref{Fig3}(a) and (b). The parallel-state Kerr and Faraday spectra exhibit broad near-infrared maxima, and the antiparallel state retains a finite Kerr response with vanishing Faraday response across the simulated wavelength range.

Figures~\ref{Fig3}(c) and (d) show the measured Kerr and Faraday angle magnitudes for the two magnetic states identified from the hysteresis loop in Fig.~\ref{Fig2}(b). 
The slight imbalance between the two magnetic sections in the fabricated samples breaks spatial inversion symmetry and gives rise to a finite Tellegen contribution even in the parallel state (Fig.~\ref{Fig3}(c)). As illustrated in Fig.~\ref{Fig1}(b), this contribution to cross-polarized reflection reverses sign in the fixed laboratory basis when the illumination direction is reversed. Its interference with the gyrotropic contribution accounts for the asymmetry in the forward and backward Kerr magnitudes in Fig.~\ref{Fig3}(c). 
The Tellegen contribution cancels in cross-polarized transmission, and the parallel-state measured Faraday spectra nearly coincide (Fig.~\ref{Fig3}(d)).
Switching from the parallel to the antiparallel state
reduces the measured Faraday magnitude by a factor of \(10\)--\(15\) depending on the wavelength,
and reduces the Kerr magnitude by a factor of about \(2\) for forward
illumination and up to about \(3.5\) for backward illumination.
The weak residual Faraday signal indicates incomplete gyrotropic compensation, while the finite Kerr signal and its reduced directional asymmetry approach the ideal Tellegen signature in Fig.~\ref{Fig1}(c).

Figures~\ref{Fig3}(e--h) show the measured signed Kerr and Faraday rotation
and ellipticity as the magnetic field is swept through both saturation
states. In the saturated parallel states, the forward and backward
Kerr signals have opposite signs in both rotation and ellipticity,
as expected for a predominantly gyrotropic response. On the
antiparallel plateaus highlighted by the pink shaded regions, the Kerr signals have the same sign for both illumination
directions. Both Kerr components are positive on the negative-field
plateau and negative on the positive-field plateau, showing that
reversing both layer magnetizations reverses the Kerr signal.
The Faraday rotation and ellipticity are strongly suppressed on these
plateaus, and the residual signals retain opposite signs for the two
illumination directions. The Kerr sign pattern and the suppression of
the Faraday response support a dominant Tellegen contribution in the
antiparallel state.

Because the multilayer is much thinner than the optical wavelength, we model it as an effective electromagnetic sheet. For both the parallel and antiparallel magnetic configurations, we extract the Tellegen, gyroelectric, and gyromagnetic polarizabilities per unit area.
Following the effective-sheet formalism for bianisotropic metasurfaces, the nonreciprocal Tellegen (\(\alpha_{\mathrm{te}}\)), gyroelectric (\(\alpha_{\mathrm{ge}}\)), and gyromagnetic (\(\alpha_{\mathrm{gm}}\)) normalized polarizability surface densities are given by~\cite{SafaeiJazi2026}
\begin{equation}
\begin{aligned}
\frac{\omega\alpha_{\mathrm{te}}}{S}
&= -\frac{i}{2}
\left(r_{\mathrm{cr}}^{\rm b}-r_{\mathrm{cr}}^{\rm f}\right),\\
\frac{\omega\eta_0\alpha_{\mathrm{ge}}}{S}
&= \frac{i}{2}
\left(r_{\mathrm{cr}}^{\rm b}+r_{\mathrm{cr}}^{\rm f}+t_{\mathrm{cr}}^{\rm b}+t_{\mathrm{cr}}^{\rm f}\right),\\
\frac{\omega\alpha_{\mathrm{gm}}}{S\eta_0}
&= -\frac{i}{2}
\left(r_{\mathrm{cr}}^{\rm b}+r_{\mathrm{cr}}^{\rm f}-t_{\mathrm{cr}}^{\rm b}-t_{\mathrm{cr}}^{\rm f}\right),
\end{aligned}
\label{eq:polarizabilities}
\end{equation}
where \(r_{\mathrm{cr}}^{\rm f,b}=r_{yx}^{\rm f,b}\) and
\(t_{\mathrm{cr}}^{\rm f,b}=t_{yx}^{\rm f,b}\) are the complex
cross-polarized reflection and transmission coefficients, respectively,
for forward (\(\mathrm{f}\)) and backward (\(\mathrm{b}\)) illumination.
Here, \(\eta_0\) is the vacuum impedance and \(S\) is the surface area
used to normalize the polarizabilities. Equation~\eqref{eq:polarizabilities}
compares the two illumination directions in the same fixed laboratory
\((x,y)\) basis and for the same pair of layer magnetizations.
Supplementary Section~3 describes how the measured Kerr and Faraday
rotation and ellipticity, referenced to the respective outgoing waves,
are converted to this convention.
We use Eq.~\eqref{eq:polarizabilities}, which assumes a homogeneous
environment, as an approximate retrieval for the film at the
air--glass interface. In this retrieval, we neglect the substrate
contribution, whose measured co-polarized reflection amplitude is
approximately \(0.1\) over the wavelength range of interest
(see Supplementary Section~3).


As is seen from (\ref{eq:polarizabilities}), to extract the polarizabilities, we need to measure the complex cross-polarized reflection and transmission coefficients. We determine them from the measured Kerr and Faraday responses together with the co-polarized reflection and transmission coefficients (see Supplementary Section 3). 
Figure~\ref{Fig4} compares the experimentally extracted and numerically calculated normalized polarizabilities for the parallel and antiparallel magnetic configurations. The experimentally extracted polarizabilities reveal a clear contrast between the parallel and antiparallel configurations. In the parallel configuration (Fig.~\ref{Fig4}(a)), the gyroelectric contribution dominates over the Tellegen response, accompanied by a significant gyromagnetic contribution. 
The finite Tellegen response in this state originates from the slight structural asymmetry of the multilayer, as was discussed earlier.
In the ideal symmetric limit, the parallel configuration would belong to the magnetic point group \(D_{\infty h}(C_{\infty h})\). Its spatial-inversion symmetry would forbid diagonal magnetoelectric coupling, requiring \(\alpha_{\mathrm{te}}=0\). This can be seen from the dashed turquoise line in Fig.~\ref{Fig4}(a) for the simulated ideally symmetric multilayer.

When the magnetizations of the two magnetic sections are reversed relative to one another, the gyrotropic contributions associated with the two sections acquire opposite signs and largely cancel. The Tellegen contribution, in contrast, remains substantial, as shown in Fig.~\ref{Fig4}(b), and becomes dominant. In the ideal structurally symmetric limit, with equal and opposite magnetizations, the antiparallel configuration belongs to the magnetic point group \(D_{\infty h}(D_\infty)\). Its combined spatial-inversion and time-reversal (\(\mathcal{PT}\)) symmetry forbids effective gyroelectric and gyromagnetic responses (see red and yellow dashed lines in Fig.~\ref{Fig4}(b)) while allowing nonzero diagonal Tellegen coupling.
Consequently, the antiparallel configuration strongly reduces the gyrotropic response while enhancing the Tellegen coupling contribution. The experimentally extracted polarizabilities thus reveal that magnetic compensation selectively suppresses the gyrotropic channels while preserving a pronounced Tellegen response, resulting in a predominantly pure Tellegen response.

The experimental and numerical results show good agreement in both magnetic configurations, reproducing the principal spectral features and relative magnitudes of the extracted polarizabilities. The agreement is closer for the antiparallel state, where the cancellation of the gyrotropic contributions is reproduced by the symmetric model. 


\begin{figure}[t]
\centering
\includegraphics[width=\columnwidth]{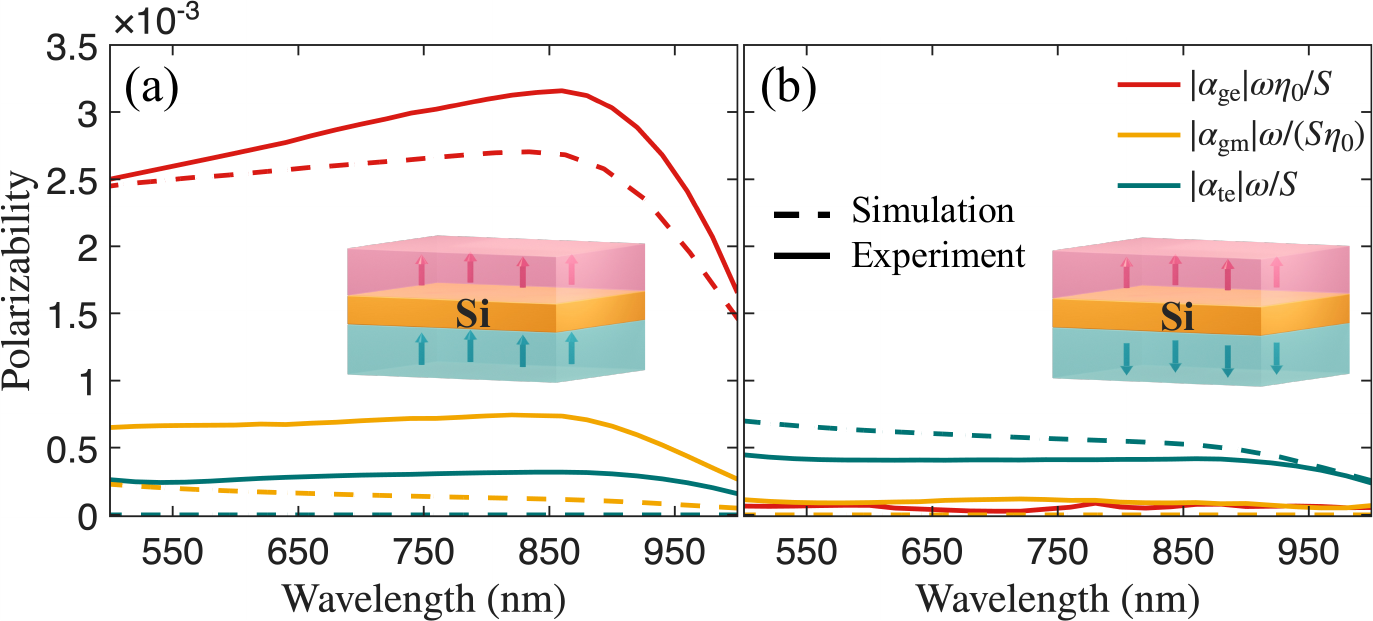}
\caption{\textbf{Experimental and numerical polarizabilities of the Co/Pt-based multilayer.}
Tellegen (\(\alpha_{\mathrm{te}}\)), gyroelectric (\(\alpha_{\mathrm{ge}}\)), and gyromagnetic (\(\alpha_{\mathrm{gm}}\)) polarizabilities for \textbf{(a)} parallel and \textbf{(b)} antiparallel magnetic configurations.}
\label{Fig4}
\end{figure}

\begin{figure*}[t]
    \centering
    \includegraphics[width=0.82\textwidth]{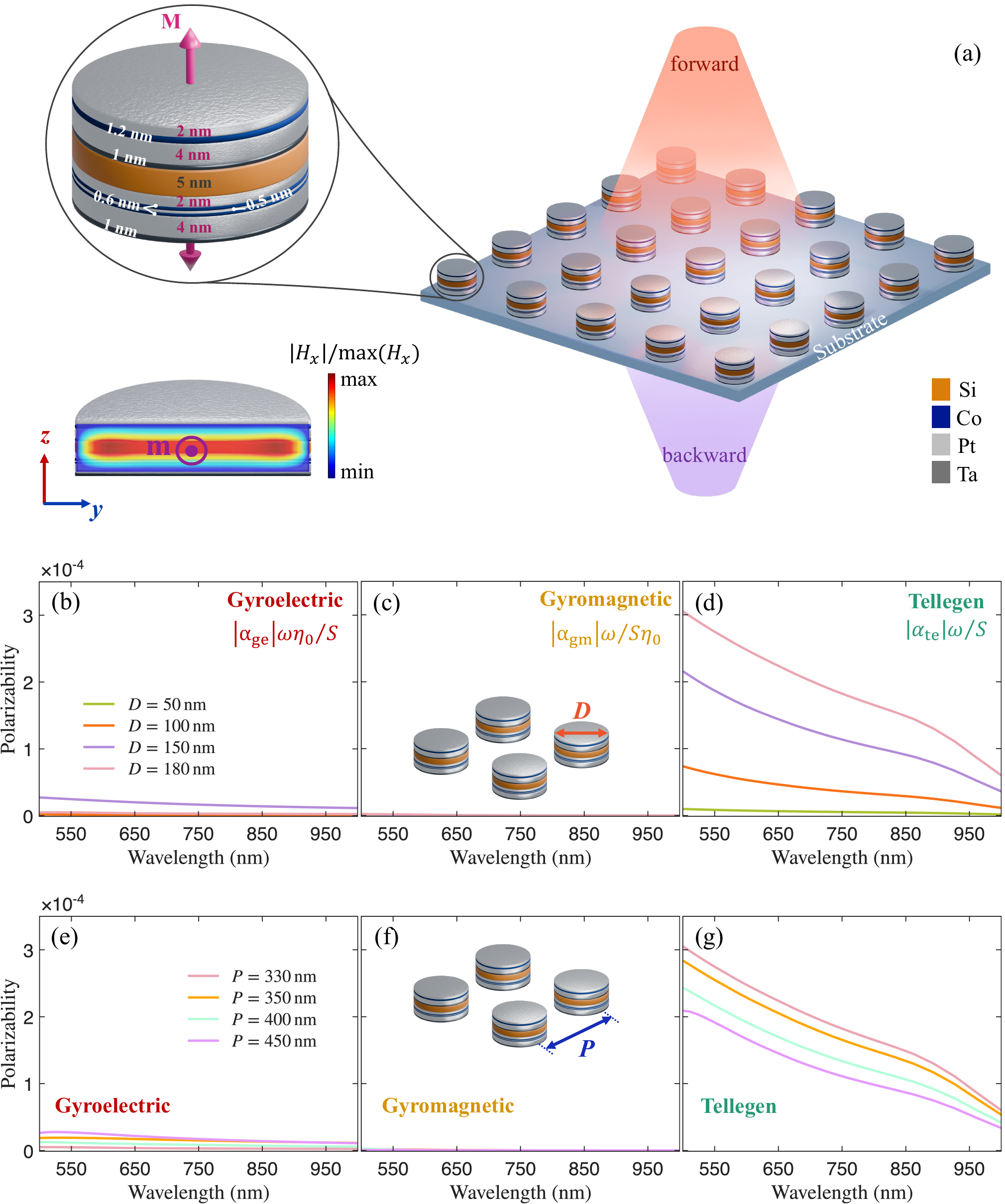}
    \caption{\textbf{Numerical characterization of the nanodisk metasurface.}
    \textbf{(a)} Schematic of the magnetically compensated nanodisk and its periodic array, illustrating the forward and backward illumination used to extract the co-polarized and cross-polarized scattering coefficients. The magnetic-field distribution of the resonant mode at the center of the nanodisk is shown at a free-space wavelength of \(870~\mathrm{nm}\).
    \textbf{(b--d)} Gyroelectric, gyromagnetic, and Tellegen polarizabilities for different nanodisk diameters \(D\) at a fixed periodicity \(P=330~\mathrm{nm}\).
    \textbf{(e--g)} Corresponding polarizabilities for different periodicities \(P\) at a fixed nanodisk diameter \(D=180~\mathrm{nm}\).}

    \label{Fig5}
\end{figure*}

\begin{figure*}[t]
    \centering
    \includegraphics[width=\textwidth]{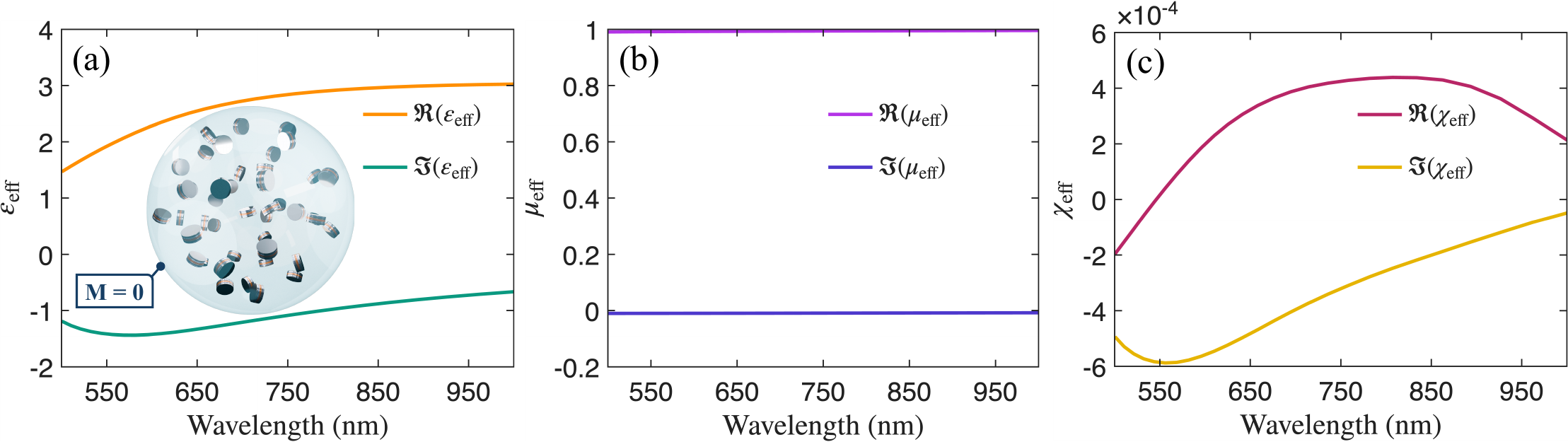}
    \caption{\textbf{Effective response of the isotropic metamaterial composed of magnetically compensated nanodisks.}
    \textbf{(a)} Relative permittivity, \(\varepsilon_{\mathrm{eff}}\),
    \textbf{(b)} relative permeability, \(\mu_{\mathrm{eff}}\),
    \textbf{(c)} and effective Tellegen response, \(\chi_{\mathrm{eff}}\), of a random dispersion of nanodisks in water at a volume concentration of \(N_V=0.1\). The inset in \textbf{(a)} illustrates the isotropic metamaterial composed of randomly distributed nanodisks.
    \label{Fig6}}
\end{figure*}

\subsection{Tellegen metasurfaces based on magnetically compensated nanodisks}

The pronounced Tellegen response and suppressed gyrotropic contributions of the ultrathin Co/Pt-based multilayer multilayer motivate exploring its potential for realizing a pure optical Tellegen response in a subwavelength architecture. We therefore consider a periodic array of magnetically compensated nanodisks, as illustrated in Fig.~\ref{Fig5}(a), and evaluate its optical response using full-wave simulations for forward and backward illumination. The corresponding Tellegen, gyroelectric, and gyromagnetic normalized polarizabilities are obtained from the cross-polarized scattering coefficients using Eqs.~\ref{eq:polarizabilities}. Here, \(S=P^2\) is the unit-cell area, where \(P\) is the lattice period.

Across the investigated geometries, the Tellegen polarizability remains the dominant nonreciprocal contribution, while the gyromagnetic response is suppressed to a negligible level. A weak gyroelectric contribution persists, but remains substantially smaller than the Tellegen response. Increasing the nanodisk diameter enhances the Tellegen response (Fig.~\ref{Fig5}(d)). By contrast, increasing the lattice period reduces the normalized response (Fig.~\ref{Fig5}(g)), reflecting the surface normalization rather than necessarily indicating a reduction in the intrinsic magnetoelectric response of an individual nanodisk. 
The filling-fraction-normalized spectra in the Supplementary Section~4 show that the Tellegen response varies less with both nanodisk diameter and lattice period when expressed per unit area occupied by the nanodisks.

The magnetic-field distribution of the mode at a free-space wavelength of \(870~\mathrm{nm}\) is shown in Fig.~\ref{Fig5}(a). The nanodisk is excited by a standing wave with an \(x\)-polarized electric-field antinode at its center. This excitation induces an \(x\)-oriented magnetic dipole moment within the nanodisk in agreement with Fig~\ref{Fig1}(c), illustrating the Tellegen effect. 

The Tellegen response does not exhibit high-quality-factor spectral resonances, as the 5-nm Si spacer is insufficiently thick to support a strong Mie-type resonances~\cite{Nat.Commun.Safaei2024}. 
Increasing the Si spacer thickness could strengthen resonant
magnetoelectric coupling. In the nanodisk simulations, we prescribe
opposite out-of-plane magnetizations in the two magnetic sections
of each nanodisk.

The simulated polarizabilities show that the substantial Tellegen
response of the continuous multilayer persists in arrays of subwavelength nanodisks with this antiparallel configuration. The gyrotropic contributions remain weak, so the Tellegen response dominates the nonreciprocal optical response of the metasurface.



\subsection{Isotropic three-dimensional Tellegen metamaterials}

The realization of an isotropic Tellegen response in artificial materials can be pursued by dispersing Tellegen meta-atoms shown in Fig.~\ref{Fig5}(a) with randomized orientations in a host medium, such that the local magnetoelectric response is retained while the ensemble exhibits an isotropic effective response. This concept was previously proposed using spontaneously magnetized magnetic--dielectric meta-atoms to realize bulk isotropic Tellegen media~\cite{Nat.Commun.Safaei2024,SafaeiJazi2026}. Nevertheless, a key limitation of the previously proposed  Tellegen meta-atoms was their finite remanent magnetic moment, which could lead to magnetic dipole--dipole interactions and promote undesirable particle agglomeration inside a Tellegen colloid. On the contrary, the antiparallel layer magnetizations of the proposed nanodisks substantially suppress their net magnetic moments and thereby reduce such interactions. This property provides a more favorable basis for maintaining a stable dispersion of meta-atoms and realizing an isotropic Tellegen medium without the strong magnetic interactions associated with individually magnetized particles. To examine the feasibility of this approach, we perform full-wave simulations of a random dispersion of the designed magnetically compensated nanodisks in water at a volume concentration of \(N_V=0.1\), as illustrated in the inset of Fig.~\ref{Fig6}(a).

The resulting effective constitutive parameters are presented in Fig.~\ref{Fig6}(a-c). The effective permittivity in Fig.~\ref{Fig6}(a) exhibits the expected dispersive response of the composite. The effective permeability in Fig.~\ref{Fig6}(b) remains essentially unity over the investigated spectral range, with \(\operatorname{Re}(\mu_{\mathrm{eff}})\) close to one and a negligible imaginary part, indicating an effectively nonmagnetic optical response of the metamaterial. Most importantly, the effective Tellegen response shown in Fig.~\ref{Fig6}(c) remains pronounced throughout the spectral range. Thus, the Tellegen response is preserved in a random distribution of nanodisks, demonstrating that the local magnetoelectric coupling survives spatial and orientational averaging and gives rise to a substantial isotropic effective Tellegen response.

The magnitude of the effective Tellegen response obtained here is comparable to those reported for the previously proposed isotropic optical Tellegen metamaterials based on magnetic--dielectric nanocylinders and nanocones~\cite{Nat.Commun.Safaei2024,SafaeiJazi2026}, while remaining substantially larger than the magnetoelectric response of known natural materials. Notably, this response is obtained using nanodisks with a total thickness of only approximately \(22~\mathrm{nm}\), compared with the approximately \(130~\mathrm{nm}\) height of the magnetic--dielectric nanoscatterers employed in the previously demonstrated optical Tellegen platform.
\section{Discussion}

Our results establish magnetic compensation by antiparallel stacking as a practical strategy for isolating optical Tellegen coupling from competing gyrotropic responses. 
By combining antiparallel magnetization with an optimized multilayer 
architecture, we experimentally demonstrate a pronounced Tellegen response 
with strongly suppressed gyroelectric and gyromagnetic contributions in an 
ultrathin film. Importantly, the underlying physical mechanism is not 
restricted to the specific Co/Pt multilayer investigated here. Spatially 
separated magnetic layers with antiparallel out-of-plane magnetizations 
can support an effective optical Tellegen response without relying on 
either resonant enhancement or intrinsic magnetoelectric coupling at the 
material level. Measurements of two additional fabricated film configurations, 
presented in Supplementary Section~2, further illustrate the flexibility 
of this design principle. Exchange-coupled perpendicular SAFs are used as reference or pinned
structures in magnetic tunnel junctions and spin valves~\cite{Duine2018}.
Their spatially separated antiparallel magnetizations provide a
related geometry in which to explore optical Tellegen coupling.

Beyond continuous films, our simulations show that magnetically compensated nanodisks retain a substantial effective Tellegen response in ensembles with random positions and orientations. Their compensated magnetic moment is also expected to weaken magnetic dipole--dipole interactions and mitigate magnetically driven aggregation, addressing a practical obstacle to assembling spontaneously magnetized meta-atoms into colloidal media. Magnetic compensation thus offers complementary advantages for isolating the optical magnetoelectric response and facilitating the realization of isotropic three-dimensional Tellegen metamaterials.

By suppressing competing gyrotropic contributions, this platform could provide a controlled setting for studying optical analogues of axion electrodynamics and developing ultrathin nonreciprocal components whose response is governed primarily by magnetoelectric coupling. Translating these opportunities into bulk optical media will require experimental fabrication and dispersion of nanodisks, verification of their colloidal stability, and retention of the antiparallel magnetic state. Further optimization of the multilayer architecture and nanodisk geometry could strengthen the Tellegen response while maintaining magnetic compensation and suppressing residual gyrotropy.

\section{Methods}

\subsection{Simulation}\label{simulation}

Full-wave electromagnetic simulations were performed using COMSOL Multiphysics with a frequency-domain solver. In the continuous-film model, the two Co/Pt-based magnetic sections were modelled as planar slabs separated by a silicon spacer. In the nanodisk metasurface model, the corresponding magnetic sections were represented by vertically aligned homogeneous effective nanodisks, separated by a silicon nanodisk. The two magnetic sections had identical thicknesses in both geometries. The magnetic slabs and nanodisks were assigned experimentally determined complex anisotropic permittivity tensors, obtained from spectroscopic ellipsometry and polar Kerr measurements of a reference Co/Pt multilayer designed to reproduce the Co-to-Pt material ratio of the magnetic sections in the fabricated multilayer (see Supplementary Section 5).

The silicon spacer was modelled using the optical dispersion data reported in \cite{Si}. Its thickness was identical in the continuous multilayer and metasurface geometries, ensuring consistency between the two models.

For the metasurface simulations, periodic boundary conditions were applied along the in-plane directions of the unit cell to represent an infinite periodic array. Plane-wave illumination with controlled polarization was applied from either side of the structure. 
The complex reflection and transmission coefficients were obtained from the simulated scattering parameters and used to determine the polarization-conversion response. 
The resulting forward and backward scattering coefficients were subsequently used to extract the Tellegen, gyroelectric, and gyromagnetic polarizabilities using the effective-sheet formalism described in the main text.

\subsection{Sample fabrication}
\label{Sample fabrication}

The ultrathin multilayer films were deposited on $22 \times 22 \times 0.3$~mm$^3$ glass substrates by magnetron sputtering using a Kurt J. Lesker sputtering system. All layers were deposited at room temperature. The base pressure of the deposition chamber was maintained at approximately \(8\times10^{-8}\) mbar. During sputter deposition, the Ar working pressure was set to \(1.1\times10^{-2}\) mbar for Co and \(3.9\times10^{-3}\) mbar for Pt. The Ta, Pt, Co, and Si layer thicknesses were controlled during deposition according to the multilayer designs described in the main text and Supplementary.

\subsection{Magneto-optical characterization}\label{MO_characterization} 

The magneto-optical response of the ultrathin multilayer films was characterized using an NKT SuperK EXW-12 supercontinuum laser coupled to an acousto-optical tunable filter (AOTF), providing wavelength-selectable illumination over 500–1400 nm. The AOTF provides two spectral output ranges, VIS/NIR (500–900 nm) and NIR2 (800–1400 nm). A focusing doublet, Glan–Thompson polarizer, and silver D-shaped mirror were used to direct and focus the incident light onto the sample, which was positioned between the poles of a 3470 GMW electromagnet. Measurements were performed at normal incidence.
For backward illumination, we kept the sample fixed and reversed the
optical path so that the incident beam entered through the glass
substrate. We also reversed the polarity of the applied magnetic field
for the backward measurements.

The magneto-optical Kerr and Faraday effects were measured simultaneously in reflection and transmission, respectively. The reflected and transmitted beams from the sample were each passed through a photoelastic modulator (I/FS50, Hinds Instruments) followed by a Glan–Thompson polarizer with its transmission axis set to \(45^\circ\). The polarization-modulated signals were detected using one channel of a balanced photodetector (PDB250A2, Thorlabs) and demodulated using lock-in amplifiers operating at 50 kHz (Signaloc 2100, Hinds Instruments) and 100 kHz (SR830 DSP, Stanford Research Systems). The resulting signals were used to determine the Kerr and Faraday rotation (\(\theta\)) and ellipticity (\(\epsilon\)) spectra. The magnitudes of the Kerr and Faraday angles were then calculated as
\[
\Phi_{\mathrm{K}}=\sqrt{\theta_{\mathrm{K}}^2+\epsilon_{\mathrm{K}}^2},
\qquad
\Phi_{\mathrm{F}}=\sqrt{\theta_{\mathrm{F}}^2+\epsilon_{\mathrm{F}}^2}.
\]

For each Kerr and Faraday hysteresis loop, we estimated the static
polarization background as the arithmetic mean of the signed signals
at positive and negative magnetic saturation. We subtracted this
offset from every point in the corresponding loop.

To ensure reproducibility, measurements were performed at multiple regions of each ultrathin multilayer film. The spectra obtained from different regions showed good agreement, and the reported Kerr and Faraday spectra represent the corresponding averaged measurements.

\section*{Acknowledgments}
S.S.J. and V.A.  acknowledge the Academy of Finland (Project No. 356797). V.A.  acknowledges the PREIN Flagship (Project No. 320167) and the Finnish Foundation for Technology Promotion.

\section*{Competing interests}
The authors declare no competing interests.

\section*{Availability of data and materials}
The authors declare that the data supporting the findings of this study are available within the paper, in the Supplementary file, and are available from the corresponding authors upon request. 

\section*{Author contributions}

S.S.J. and V.A. conceived the study. S.S.J., J.H., and R.M. performed the experiments, and S.S.J. analysed the experimental data. S.S.J. performed the numerical simulations. S.v.D. and V.A. supervised the work. S.S.J. drafted the manuscript, and the authors contributed to its review and revision.

\section*{References}
\bibliography{references}

\end{document}